\documentclass[aps,prd,superscriptaddress,notitlepage,nofootinbib,twocolumn]{revtex4-2}
\usepackage[T1]{fontenc}
\usepackage[utf8]{inputenc}
\usepackage{amsmath,amssymb,mathtools,microtype,cancel}
\usepackage[hidelinks]{hyperref}

\newcommand{\Tr}{\mathrm{Tr}}

\begin{document}

\title{A pre-geometric route to JT gravity, Schwarzian quantum mechanics and SYK}

\author{Andrea Addazi}
\email{addazi@aqnu.edu.cn}
\affiliation{School of Physics and Astronomy, Anqing Normal University, Anqing 246011, People's Republic of China}
\affiliation{Institute of Astronomy and Astrophysics, Anqing Normal University, Anqing 246133, China}
\affiliation{CAS Key Laboratory for Research in Galaxies and Cosmology, School of Astronomy and Space Science, University of Science and Technology of China, Hefei 230026, China}
\affiliation{Laboratori Nazionali di Frascati INFN, Frascati (Roma), Italy, EU}

\date{\today}

\begin{abstract}
We study the two-dimensional version of pre-geometric gravity based on
the Anti-de Sitter gauge algebra \(\mathfrak{so}(1,2)\simeq\mathfrak{sl}(2,\mathbb{R})\).
The fundamental fields are a gauge connection and an adjoint scalar,
and the only available invariants are built with the densitized spacetime
symbol and the internal epsilon tensor. We establish a fundamental
dichotomy in the emergent theory. First, without assuming any spontaneous
symmetry breaking (SSB), the lower-dimensional MacDowell--Mansouri term
becomes the full Jackiw--Teitelboim (JT) action, including the dilaton
field and the cosmological constant, while preserving the full
\(SL(2,\mathbb{R})\) gauge group. Second, to demonstrate the emergence
of a metric tensor, SSB is necessary: the scalar must acquire a vacuum
expectation value to break the symmetry and generate the emergent
zweibein, metric, inverse metric, and volume element. We can use this SSB
dictionary to construct pre-geometric kinetic terms for scalar, spinor,
and Yang--Mills matter fields that reduce to their standard covariant
forms in the broken phase. Finally, the BF defect potential is introduced
as a pre-geometric scalar potential, establishing a bridge to the boundary
Schwarzian/SYK correspondence. We show that while the MacDowell--Mansouri
term yields a vanishing boundary contribution under Dirichlet conditions,
the scalar potential provides a non-trivial boundary term in the presence
of a string-like defect, serving as the origin of the Schwarzian coupling.
\end{abstract}
\maketitle

\section{Introduction}
\label{sec:intro}

Einstein gravity might not be fundamental, but could instead emerge from the spontaneous symmetry breaking of a larger gauge symmetry. The MacDowell--Mansouri \cite{macdowell:unified} and Wilczek \cite{wilczek:gauge} formulations showed that the Einstein--Hilbert action and the cosmological constant can arise from a gauge theory of \(SO(1,4)\) or \(SO(2,3)\) broken to the Lorentz group
-- See Refs. \cite{Addazi:2024rzo,Addazi:2025vbw,Addazi:2025qkc,Addazi:2025gcl,Addazi:2025zqf,Addazi:2026pel,Addazi:2026oat,Addazi:2026wsk,Addazi:2026szh,Addazi:2026kam,Addazi:2026ulq,Addazi:2026eto,Addazi:2026suu,Addazi:2026lan,Addazi:2026jdg,Addazi:2026zzu,Addazi:2026niu,Addazi:2026ijz,Addazi:2026vzz} for recent developments. 

In this paper we specialize to \(D=2\), where the pre-geometric
construction can be carried out explicitly and where the emergent
theory is under excellent control at classical and quantum level. The gauge algebra is
\(\mathfrak{so}(1,2)\simeq\mathfrak{sl}(2,\mathbb{R})\), the same
non-compact real form that underlies the BF formulation of
Jackiw--Teitelboim (JT) gravity. The exact quantization of Euclidean JT
gravity as a BF theory with a loop defect, and the identification of its
boundary dual as the Schwarzian, were given by Iliesiu, Pufu, Verlinde,
and Wang \cite{Iliesiu:2019xuh}; we refer to this work as IPVW below
and use its conventions for the BF+defect construction throughout the
bridge sections. 
We summarize the foundations and developments on JT/Schwarzian/SYK correspondence as follows. 
The Schwarzian partition function and its one-loop
exactness were established in Ref.~\cite{Stanford:2017thb}, and the
soft-mode derivation of the Schwarzian from the
Sachdev--Ye--Kitaev (SYK) model in Ref.~\cite{Kitaev:2018wpr}. The
Maldacena--Stanford analysis of the SYK model and of its gravity dual
was given in Ref.~\cite{Maldacena:2016hyu}. The JT theory itself was
introduced in Refs.~\cite{Teitelboim:1983ux,Jackiw:1984je}, and its
relation to the Schwarzian and to near-extremal black holes was
developed in Refs.~\cite{Maldacena:2016upp,Jensen:2016pah,Engelsoy:2016xyg}.
The first-order BF formulation of JT gravity, which is the one used in
this paper, was developed in
Refs.~\cite{Isler:1989ve,Chamseddine:1989nu,Cangemi:1992bn}. The
framework of generalized global symmetries, which underlies the
one-form symmetry analysis of the \(\mathbb{R}\)-extension, is reviewed
in Refs.~\cite{Gaiotto:2014kfa,Gaiotto:2017yup}, and the
central-extension structure of the two-dimensional Poincar\'e group is
discussed in Ref.~\cite{Tuynman:1987}. The quantization of the JT model
in this first-order form was studied in
Ref.~\cite{Constantinidis:2009sn}, and the boundary-condition menagerie
relevant to the identification was discussed in
Ref.~\cite{Grumiller:2017xhb}. The role of defects in JT quantum
gravity was explored in Ref.~\cite{Mertens:2019aqm}, the Wilson-line
perspective on the Schwarzian in Ref.~\cite{Blommaert:2018oro}, the
conformal bootstrap of the Schwarzian in Ref.~\cite{Mertens:2017mtv},
and the correlation functions of the Schwarzian in
Ref.~\cite{Belokurov:2018bon}. The original SYK literature is reviewed
in Refs.~\cite{Kitaev:talks,Polchinski:2016xgd}, the disorder-free and
tensor-model variants were discussed in
Refs.~\cite{Witten:2016iux,Klebanov:2016xxf}, the all-point correlation
functions in Ref.~\cite{Gross:2017lnq}, and the line of CFTs
interpolating between generalized free fields and SYK in
Ref.~\cite{Gross:2017uqr}. The chaos properties of the Schwarzian and
of near-AdS\(_2\) holography, and the connection to traversable
wormholes, were discussed in
Refs.~\cite{Maldacena:2017axo,Maldacena:2018lmt}. The representation
theory of \(SL(2,\mathbb{R})\) and of its universal cover, which
underlies the \(6j\)-symbols of the Schwarzian, was developed in
Refs.~\cite{Kitaev:2017hnr,Repka:1976,Repka:1978,Matsushita,Groenevelt:2003,Groenevelt:2006}.
The two-dimensional Yang--Mills and matrix-model results that underlie
the topology expansion of JT gravity were developed in
Refs.~\cite{Migdal:1975zf,Witten:1991we,Blau:1991dp}, and the
matrix-model description of JT gravity was given in
Ref.~\cite{Saad:2019lba}. The probe-particle and entanglement
interpretations of the Wilson lines were discussed in
Refs.~\cite{Lin:2018pok,Blommaert:2018ouw}, the relation between the
first-order and second-order formulations, and the role of
diffeomorphisms versus gauge transformations, was clarified in
Ref.~\cite{Schaller:1994es}, and the interpretation of the JT dilaton
in terms of the size of the compactification in near-extremal black
holes was discussed in Ref.~\cite{Callan:1992rs}. 

In this work, we elaborate on two distinct possibilities for the
pre-geometric theory, which address different physical requirements:
the unbroken phase, with the full \(SL(2,\mathbb{R})\) gauge symmetry
and no spontaneous symmetry breaking, and the broken phase, with the
symmetry spontaneously broken to \(SO(2)\simeq U(1)\).

In the unbroken phase, as shown in Sec.~\ref{sec:JT}, the pre-geometric
operator \(O_1=\epsilon^{mn}\epsilon_{ABC}F_{mn}^{AB}\Phi^C\) becomes
the \emph{full} JT action, dilaton fluctuation included, simply by
choosing a time-unitary gauge condition. In this construction the gauge group remains the full
\(SL(2,\mathbb{R})\), and no vacuum expectation value, no Higgs
potential, and no spontaneous symmetry breaking are required. The
quadratic term of the pre-geometric scalar operator \(O_2V(|\Phi|)\) is
identified with the BF defect potential of IPVW \cite{Iliesiu:2019xuh},
which is the precise bridge from the bulk JT matching to the boundary
Schwarzian, SYK, and \(2\)D/\(1\)D holography.

In the broken phase, the scalar acquires a vacuum expectation value,
the symmetry is reduced to \(SO(2)\simeq U(1)\), and the tetrads acquire the
geometric interpretation required to construct \(g_{mn}\), \(g^{mn}\),
and \(e\equiv {\rm det}(e_{m}^a)\) (Sec.~\ref{sec:dictionary}). With the same dictionary we can 
build the pre-geometric kinetic terms for scalar, spinor, and
Yang--Mills fields, which reproduce the standard generally covariant
Standard Model terms in the broken phase.

Finally, the boundary theory of the pre-geometric action is discussed
in Sec.~\ref{sec:boundary-pregeo}. The \(O_1\) term has a vanishing
boundary contribution under Dirichlet conditions. The \(O_2V\) term,
however, contains two derivatives and can produce a non-trivial boundary
term if we impose the pre-geometric analogue of Neumann conditions.
This boundary term is precisely what the BF+defect construction requires:
a string-like defect that is brought to the boundary, supplying the
counterterm necessary for the Neumann condition and giving rise to the
Schwarzian coupling. 

The paper is organized as follows. Section~\ref{sec:pregeo} sets up the
pre-geometric theory in \(D=2\), the boundary theory, the SSB
dictionary, and the matter couplings. Section~\ref{sec:JT} derives
Euclidean JT without SSB and compares with the Euclidean BF
formulation. Section~\ref{sec:bridge} presents the BF+defect bridge and
the Schwarzian statement. Section~\ref{sec:conclusions} concludes. The
appendix collects the background material.

\section{Pre-geometric gravity in \texorpdfstring{\(D=2\)}{D=2}}
\label{sec:pregeo}

\subsection{Fundamental fields and action}
\label{sec:fields}

We work in Euclidean signature with gauge algebra \(\mathfrak{so}(1,2)\simeq\mathfrak{sl}(2,\mathbb{R})\). The fundamental fields are a connection \(A_m^{AB}=-A_m^{BA}\) with \(A,B=0,1,2\) and an adjoint scalar \(\Phi=\Phi^AP_A\), with \(P_A\) the generators of symmetry. The internal index is raised and lowered with \(\eta_{AB}={\rm diag}(-1,1,1)\), and the invariant tensor is \(\epsilon^{ABC}\). The path integral is over \(A_m^{AB}\) and \(\Phi^A\) with the flat measure on the space of connections and scalars, matching the BF measure of Ref.~\cite{Iliesiu:2019xuh}.\footnote{The flat measure is a natural one in the first-order formulation, and it is the measure used in the BF+defect construction of Ref.~\cite{Iliesiu:2019xuh}. } Because there is no background metric, the only objects available to build invariants are the densitized symbol \(\epsilon^{mn}\) (weight \(-1\)) and the internal \(\epsilon^{ABC}\). Standard kinetic terms such as \((D_m\Phi^A)^2\) or \(F_{mn}^{AB}F^{mn}_{AB}\) cannot be written, because they require a metric to contract space-time indices; the only available operators are those built with \(\epsilon^{mn}\) and \(\epsilon^{ABC}\), such as the two below. The two independent gauge-invariant operators of lowest dimension are therefore
\begin{equation}
O_1=\epsilon^{mn}\epsilon_{ABC}F_{mn}^{AB}\Phi^C,\quad
O_2=\epsilon^{mn}\epsilon_{ABC}D_m\Phi^AD_n\Phi^B\Phi^C.
\label{eq:O12}
\end{equation}
These operators play, in two dimensions, the same role that the MacDowell–Mansouri term and the pre-geometric volume term play in Ref.~\cite{Addazi:2024rzo}.
We use the convention \(\epsilon_{012}=\epsilon^{012}=1\). The action is
\begin{equation}
S=\int d^2x\left[k_1O_1+k_2O_2V(|\Phi|)\right],
\label{eq:action}
\end{equation}
where \(O_2\) enters through its absolute value, \(|O_2|\), to avoid sign ambiguities in the potential, and \(k_2\) absorbs the overall coefficient of the potential.
Concerning the potential,
one can distinguish classes 
leading to SSB with a VeV scale 
\begin{equation}
\label{SSB}
\langle \Phi \rangle=v \delta^{A}_{0}\, ,
\end{equation}
which will lead to Euclidean 2d gravity 
from $SO(1,2) \rightarrow SO(2)$ or $SL(2,\mathbb{R})\rightarrow U(1)$. 
In this case, the tetrads will not transform anymore as gauge potential components and they will 
follow the transformation of the metric tensor through the 
relation $g^{mn}=\eta^{ab}e_{a}^{m}e_{b}^{n}$.
A simple potential for SSB has the double well form 
\begin{equation}
\label{pot}
O_2 [{\rm Tr}(\Phi)^2-v^2]^2\, .
\end{equation}

However, since gravitational potentials are not propagative,
we can avoid to break spontaneously the symmetry 
since, as we will see, the whole pre-geometric 
theory will directly provide the whole $SL(2,\mathbb{R})$
invariant JT gravity, including the only propagative degree of freedom 
which is the dilaton field. Therefore, 
 we will do not assume that \(V\) has a minimum or that \(\Phi\) acquires a non-zero vacuum expectation value. The role of \(V\) is to provide, through its expansion around a background, the defect potential of the BF formulation, as we show in Sec.~\ref{sec:defect-potential}. The bulk theory has no potential in the simplest case \(V=0\), and it is then the pre-geometric analogue of the BF action, with the same field content and the same gauge invariance.

\subsection{The PGG boundary theory}
\label{sec:boundary-pregeo}

It is worth stating explicitly what the boundary theory of the
pre-geometric action is.

The pre-geometric action \eqref{eq:action} is a bulk
integral with no boundary term added by hand. The variation of the
\(O_1\) term gives
\begin{equation}
\delta O_1=\epsilon^{mn}\epsilon_{ABC}\left(\delta F_{mn}^{AB}\,\Phi^C
+F_{mn}^{AB}\,\delta\Phi^C\right),
\label{eq:variation-O1}
\end{equation}
and the first term is a total derivative,
\(\delta F_{mn}^{AB}=2\partial_{[m}\delta A_{n]}^{AB}+\cdots\), so the
boundary term is proportional to
\(\epsilon^{mn}\epsilon_{ABC}\Phi^C\,\delta A_n^{AB}\) evaluated on
\(\partial M\). Under Dirichlet conditions on the connection,
\(\delta A|_{\partial M}=0\), this boundary term vanishes, and no
boundary term needs to be added to the action. This is the same
statement as in pure BF theory with Dirichlet boundary conditions
(Sec.~\ref{sec:BF-comp}): the bulk is topological and the boundary
theory is empty.

The \(O_2V\) term is different. The operator \(O_2\) contains two
covariant derivatives of the scalar,
\begin{equation}
O_2=\epsilon^{mn}\epsilon_{ABC}D_m\Phi^AD_n\Phi^B\Phi^C,
\label{eq:O2-recap}
\end{equation}
so its variation produces a boundary term with a single derivative
acting on the variation of the scalar:
\begin{equation}
\delta O_2=\epsilon^{mn}\epsilon_{ABC}\left(2D_m\Phi^A\,\delta D_n\Phi^B\,\Phi^C
+D_m\Phi^AD_n\Phi^B\,\delta\Phi^C\right).
\label{eq:variation-O2}
\end{equation}
The first term is a total derivative in the covariant sense, and its
boundary contribution is proportional to
\(\epsilon^{mn}\epsilon_{ABC}D_m\Phi^A\,\Phi^C\,\delta\Phi^B\)
evaluated on \(\partial M\). Under Dirichlet conditions on the scalar,
\(\delta\Phi|_{\partial M}=0\), this term vanishes. 
We will see later that a non-trivial boundary term
can be obtained introducing a loop defect.

\subsection{The pre-geometric dictionary in two dimensions}\label{sec:dictionary}

To show that a metric theory of gravity can emerge consistently in \(D=2\), we must derive not only the effective metric \(g_{mn}\) but also its inverse \(g^{mn}\) and the volume element \(e=\sqrt{g}\). Because the internal space is three-dimensional, the epsilon tensor \(\epsilon_{ABC}\) has three indices, which makes the dictionary much simpler than in the \(D=4\) case.

We assume that the scalar field acquires a vacuum expectation value (VEV) along the \(P_0\) direction, \(\langle\Phi^A\rangle = v \delta^A_0\), which breaks the gauge group \(SO(1,2) \to SO(2)\). The fluctuation around this VEV is \(\Phi^A = (v + \delta\Phi)\delta^A_0\). The components of the connection along the broken directions become the zweibein, while the component along the unbroken direction becomes the spin connection.
In the following, we will introduce $a,b,c,...=1,2$ as labels of the internal gauge subgroup obtained after SSB. 

The effective metric is constructed from the quadratic combinations of the connection components along the broken directions:
\begin{equation}
m^{-2}\eta_{AB}A_m^{0A}A_n^{0B} \xrightarrow{\text{SSB}} \eta_{ab}e^a_m e^b_n = g_{mn}.
\label{eq:metric-2d}
\end{equation}
Alternatively, the metric can be constructed using the covariant derivative of the scalar. The operator 
\begin{equation}
\label{Omn}
P_{mn} \equiv \eta_{AB}D_m\Phi^A D_n\Phi^B \to v^2 m^2 \eta_{ab} e^a_m e^b_n
\end{equation}
 so that
\begin{equation}
v^{-2}m^{-2}P_{mn} \xrightarrow{\text{SSB}} g_{mn}.
\label{eq:metric-P-2d}
\end{equation}

To obtain the inverse tetrad, let us define the auxiliary field
\begin{equation}\label{eq:aux_w}
    w_A^m\equiv-\epsilon_{ABC}\epsilon^{mn}\phi^B D_n \phi^C .
\end{equation}
After the SSB, it becomes
\begin{equation}
    w_A^m\xrightarrow{SSB}v^2\epsilon_{0ab}\epsilon^{mn} A_n^{b0}=v^2m \epsilon_{ab}\epsilon^{mn}e_n^b
\end{equation}
that is proportional to the inverse tetrad multiplying the tetrad determinant.
This can be checked by considering that $e_a^m e_l^a=\delta_l^m$:
\begin{equation}\label{eq:w}
    w_a^m e_l^a\xrightarrow{SSB}v^2m \epsilon_{ab}\epsilon^{mn}e_l^ae_n^b=-v^2m e \delta^{m}_{l}\, .
\end{equation}

The $O_2$ is, after SSB, reconstructing the $e$-determinant as 
\begin{equation}
\label{constr}
O_2 \xrightarrow{SSB} v^3 \epsilon^{mn}\epsilon_{ab0}A_m^{a} A_n^b= v^{3}m^2 \epsilon^{mn}\epsilon_{ab}e_{m}^{a}e_{n}^{b}= -2v^3 m^2\, e,
\end{equation}
Thus, one can employ these last two expressions to construct 
an expression corresponding to the pre-geometric inverse tetrad.

An effective inverse metric can be reconstructed as follows:
\begin{equation}\label{eq:inverse_metric}
    4v^2 m^2 O_2^{-2}\eta^{AB}w_A^m w_B^n\xrightarrow{SSB}\eta^{ab}e_a^m e_b^n\equiv g^{mn}.
\end{equation}

The volume element \(e = \sqrt{g}\) is also generated directly by the operator \(O_1\). Expanding around the VEV,
\begin{equation}
k_1\epsilon^{mn}\epsilon_{ABC}F_{mn}^{AB}\Phi^C \xrightarrow{\text{SSB}} k_1 v \epsilon^{mn}\epsilon_{AB}F_{mn}^{AB} = 2k_1 v (R+2m^2)e.
\end{equation}

It is worth to comment on the couplings with standard model matter fields.
The correspondence principle for matter fields is the same as in \(D=4\): the pre-geometric kinetic terms must reproduce the correct generally covariant kinetic terms in the SSB phase, when the classical values of \(A_m^{AB}\) and \(\Phi^A\) are considered. In \(D=2\), such operators are
formally constructed as the same of \(D=4\) case considered in Ref.\cite{Addazi:2024rzo}
but here employing lower dimensional definitions of $w,P$ and $O_2$ (denoted $J$ in \cite{Addazi:2024rzo}) just given above.

\section{Euclidean JT gravity from \texorpdfstring{\(O_1\)}{O1}}
\label{sec:JT}

\subsection{Euclidean signature and global structure}
\label{sec:global}

The BF formulation of JT gravity is naturally written in Euclidean signature \cite{Isler:1989ve,Chamseddine:1989nu,Cangemi:1992bn,Iliesiu:2019xuh}: the manifold is Riemannian, the on-shell geometry is locally a patch of Euclidean AdS\(_2\), and the overall \(i\) in the BF action is the standard Euclidean continuation. The word ``Euclidean'' refers to the signature of the spacetime, not to the signature of the gauge group: the gauge algebra remains the non-compact \(\mathfrak{sl}(2,\mathbb{R})\simeq\mathfrak{so}(1,2)\) in both signatures. In Euclidean signature the BF identification of the connection with the geometric fields is
\begin{equation}
A=\sqrt{\frac{\Lambda}{2}}\left(e^1P_1+e^2P_2\right)+\omega\,P_0,
\label{eq:BF-identification}
\end{equation}
where \(P_A\) (\(A=0,1,2\)) are the \(\mathfrak{sl}(2,\mathbb{R})\) generators and \(A\) is a single \(\mathfrak{sl}(2,\mathbb{R})\)-valued one-form. In BF theory this identification is made from the start: \(e^1,e^2\) and \(\omega\) are components of the connection, and they acquire the interpretation of zweibein and spin connection on-shell, when \(F=0\) and the gauge transformations are identified with diffeomorphisms (Eqs.~(2.11)--(2.12) of Ref.~\cite{Iliesiu:2019xuh}). In the pre-geometric construction the same identification is made by choosing a time unitary gauge, as we show in Sec.~\ref{sec:matching}. The \(P_0\) direction is singled out by this choice, and the physical dilaton is the \(P_0\) component of the adjoint scalar. In a BF formulation of the theory,
\(\Phi=-iB\), where the factor of \(i\) is the Euclidean-signature artifact discussed in Sec.~\ref{sec:BF-comp}. (In general units the relation is \(\Phi=-16\pi i G\,B\), which reduces to \(\Phi/B=-i\) in the units \(16\pi G=1\).)

The global structure of the gauge group is a separate and physically relevant datum, because BF observables depend on the holonomy \(\tilde g=\mathcal P\exp\oint A\) and not only on the algebra. The group \(PSL(2,\mathbb{R})\) is not simply connected: its fundamental group is \(\mathbb{Z}\), and its universal cover \(\widetilde{SL}(2,\mathbb{R})\) is an infinite-sheeted cover. The Schwarzian path integral is an integral over reparametrizations \(f(\tau)\) of the boundary circle, which carry a winding number; the winding sectors are invisible in \(PSL(2,\mathbb{R})\) but contribute to the partition function. Ref.~\cite{Iliesiu:2019xuh} shows that the correct group is a central extension of \(PSL(2,\mathbb{R})\) by \(\mathbb{R}\), related to \(\widetilde{SL}(2,\mathbb{R})\), whose Plancherel measure reproduces the Schwarzian density of states exactly (see App.~\ref{app:schwarzian-spectrum}). In the pre-geometric construction the global form of the group is a separate datum, exactly as in Yang--Mills theory: the local action \eqref{eq:action} is invariant under gauge transformations with any global group having the algebra \(\mathfrak{sl}(2,\mathbb{R})\), and the choice of global group is part of the definition of the path integral. We therefore define the pre-geometric path integral as a sum over \(\mathcal G\)-bundles, with \(\mathcal G\) the central extension of \(PSL(2,\mathbb{R})\) by \(\mathbb{R}\) used in Ref.~\cite{Iliesiu:2019xuh}. The extension is not an arbitrary choice: Ref.~\cite{Iliesiu:2019xuh} shows that it is selected by the requirement that the exact partition function on the disk match the Schwarzian partition function, and that the smaller groups \(PSL(2,\mathbb{R})\) and \(\widetilde{SL}(2,\mathbb{R})\) do not reproduce it. The one-form symmetry analysis of their Sec.~3.3 makes the selection explicit. The framework of generalized global symmetries, which underlies this analysis, is reviewed in Refs.~\cite{Gaiotto:2014kfa,Gaiotto:2017yup}, and the central-extension structure of the two-dimensional Poincar\'e group is discussed in Ref.~\cite{Tuynman:1987}. This is the minimal specification that makes the bridge to the BF+defect construction of Sec.~\ref{sec:bridge} precise. We stress that \(\mathcal G\) is \emph{not} the universal cover \(\widetilde{SL}(2,\mathbb{R})\): the two share the algebra but have different fibers (\(\mathbb{R}\) versus \(\mathbb{Z}\)) and different Plancherel measures, and only the \(\mathbb{R}\)-extension reproduces the Schwarzian density of states \eqref{eq:density-of-states}.

\subsection{The matching in the background \(\bar\Phi\)}
\label{sec:matching}

We can choice a time unitary gauge condition
\begin{equation}
\label{eq:background}
\Phi^A = \Phi \, \delta^{A}_{0} \, P_{A}=(\bar\Phi + \delta \Phi)P_{0}\,,
\end{equation}
where \(\Phi\) can be separated in a background
\(\bar \Phi\) and fluctuations \(\delta \Phi\) around it.
In other words, we can restrict to a gauge constraint
where both background and fluctuations are non-zero only along the
0th component.

This is not a spontaneous symmetry breaking: the gauge group is the full \(\mathcal G\), and \eqref{eq:background} is a choice of expansion point, not a minimum of a potential. The choice of the \(P_0\) direction is made to match the BF identification \eqref{eq:BF-identification}, in which the spin connection sits along \(P_0\) and the zweibein along \(P_1,P_2\).

In this gauge, we can split the gauge potentials as
\begin{equation}
A_m^{0A}\to m\,e^A_m\quad(A=1,2),\qquad A_m^{12}\to\omega_m,
\label{eq:connection-decomp}
\end{equation}
where \(m\) is a mass parameter making the zweibein dimensionless and \(\omega_m\) is the \(SO(2)\) spin connection, the curvature decomposes as
\begin{equation}
F_{mn}^{0A}\to m\,T_{mn}^A\quad(A=1,2),\qquad
F_{mn}^{12}\to R_{mn}+2m^2e^1_{[m}e^2_{n]},
\label{eq:curvature-decomp}
\end{equation}
with \(T_{mn}^A\) the torsion and \(R_{mn}\) the two-dimensional Riemann tensor. Substituting into \(O_1\) of \eqref{eq:O12} and expanding around \(\bar\Phi\),
\begin{equation}
O_1\to 2(\bar\Phi+\delta\Phi)(R+2m^2)e+O(\delta\Phi^2),
\label{eq:O1-JT}
\end{equation}
 This is the Euclidean JT action with dilaton \(\Phi_{\rm JT}=\Phi\) and cosmological constant \(\Lambda=2m^2\), at leading order in the expansion around \(\bar\Phi\). Comparing with the JT action in the normalization
\begin{equation}
I_{\rm JT}=-\frac{1}{16\pi G}\int_M\sqrt g\,\Phi_{\rm JT}(R+\Lambda)-\frac{1}{8\pi G}\int_{\partial M}\sqrt\gamma\,\Phi_bK,
\label{eq:JT-action}
\end{equation}
we identify
\begin{equation}
\Phi_{\rm JT}=\bar\Phi+\delta\Phi,\qquad \Lambda=2m^2,\qquad \frac{1}{16\pi G}=2k_1.
\label{eq:JT-dictionary}
\end{equation}
The relative sign between \(O_1\) and the JT action is absorbed into the definition of \(k_1\): we take \(k_1<0\) so that the JT action \eqref{eq:JT-action} has the standard sign. The matching \eqref{eq:O1-JT} is exact order by order in the expansion around \(\bar\Phi\), in the background \eqref{eq:background}, and at the level of the action. It does not require a potential, a vacuum expectation value, the BF formulation, boundary conditions, or any on-shell restriction. Background on the JT action \eqref{eq:JT-action} and on its normalization is collected in App.~\ref{app:jt-schwarzian-syk}.

Varying \eqref{eq:O1-JT} with respect to \(\delta\Phi\) enforces
\begin{equation}
R+2m^2=0,
\label{eq:constant-curvature}
\end{equation}
so the bulk is locally Euclidean AdS\(_2\) with curvature radius \(\ell=1/m\). Varying the zweibein gives the dilaton equation
\begin{equation}
\nabla_m\nabla_n\Phi_{\rm JT}=m^2 g_{mn}\Phi_{\rm JT},
\label{eq:dilaton-eq}
\end{equation}
which is the standard JT dilaton equation. Thus the pre-geometric \(O_1\), expanded around the background \eqref{eq:background}, reproduces both the JT action and its equations of motion. The bulk carries no local degrees of freedom; all dynamics reside on the boundary, as we discuss in Sec.~\ref{sec:bridge} and in App.~\ref{app:schwarzian-derivation}.

\subsection{Comparison with the Euclidean BF formulation}
\label{sec:BF-comp}

JT gravity admits a first-order formulation as a BF theory with gauge algebra \(\mathfrak{sl}(2,\mathbb{R})\). In this formulation the connection is identified with the geometric fields from the start, as in \eqref{eq:BF-identification}, with no background and no symmetry breaking. We work in Euclidean signature throughout this comparison, matching the Euclidean pre-geometric construction of Sec.~\ref{sec:pregeo}, and we use the same generators \(P_A\) (\(A=0,1,2\)) as in the pre-geometric sections. The BF fields are a connection \(A\) and an adjoint scalar B, with Euclidean action
\begin{equation}
I_{\rm BF}=-i\int_M\Tr(B\,F),\qquad F=dA-A\wedge A,
\label{eq:BF-action}
\end{equation}
where the overall \(i\) is the Euclidean continuation. The generators \(P_A\) obey \([P_0,P_1]=P_2\), \([P_0,P_2]=-P_1\), \([P_1,P_2]=-P_0\), with invariant form \(\Tr(P_AP_B)=\frac12\eta_{AB}\), \(\eta={\rm diag}(-1,1,1)\). Identifying
\begin{equation}
A=\sqrt{\frac{\Lambda}{2}}\left(e^1P_1+e^2P_2\right)+\omega P_0,\qquad
B=\phi^AP_A,
\label{eq:BF-fields}
\end{equation}
the equation \(F=0\) gives the torsion-free condition and \(R=-\Lambda\), while \(DB=0\) gives the dilaton equation. The physical Euclidean dilaton is
\begin{equation}
\Phi=-i\,B^0,
\label{eq:dilaton-BF-app}
\end{equation}
in the units \(16\pi G=1\) stated in Sec.~\ref{sec:global}; in general units the relation is \(\Phi=-16 i \pi  GB^{0}\), and in Lorentzian signature the corresponding relation is real. The Euclidean JT action recovered from \eqref{eq:BF-action} is exactly the Euclidean JT action \eqref{eq:JT-action} used in Sec.~\ref{sec:JT}. The derivation from \eqref{eq:BF-action}, with all conventions, is summarized in App.~\ref{app:BF} and follows Eqs.~(2.5)--(2.8) of Ref.~\cite{Iliesiu:2019xuh}. 

The relation between the pre-geometric \(O_1\) and the Euclidean BF action is therefore a matching of two Euclidean constructions with the same field content. Expanding around the background \(\bar\Phi^A=\bar\Phi\delta^{A}_{0}\,P_A\), the identification is
\begin{equation}
\Phi^A\;\longleftrightarrow\;-i B^A,\qquad
\Phi_{JT }\longleftrightarrow\;-iB^{0}.
\label{eq:phi-BF-match}
\end{equation}

Such a matching extend also to the boundary modes.

The Euclidean BF formulation requires the central extension of \(PSL(2,\mathbb{R})\) by \(\mathbb{R}\), related to \(\widetilde{SL}(2,\mathbb{R})\), in order to reproduce the Schwarzian partition function exactly \cite{Iliesiu:2019xuh}. The pre-geometric construction specifies this extension as part of the definition of the path integral (Sec.~\ref{sec:global}).

The precise relation between the two constructions is through the defect of Sec.~\ref{sec:bridge}: the quadratic term of the pre-geometric scalar operator \(O_2V\) is the Euclidean BF defect potential, and the Euclidean BF action plus defect reproduces the full Euclidean JT action including the boundary Schwarzian.

\section{The bridge to the Schwarzian boundary}
\label{sec:bridge}

The matching of Sec.~\ref{sec:JT} is exact order by order in the expansion around \(\bar\Phi\), but it is a bulk statement. The Schwarzian is a boundary statement: it is the effective action for the reparametrization mode \(f(\tau)\) of the boundary of Euclidean AdS\(_2\). To derive it from the pre-geometric action one must (i) go on-shell in the bulk, (ii) restrict to the boundary, and (iii) choose boundary conditions. The BF+defect construction of IPVW \cite{Iliesiu:2019xuh} is the precise framework in which these three steps can be carried out exactly at the quantum level. The quadratic term of the pre-geometric scalar operator \(O_2V\) is identified with the BF defect potential, and this is the precise bridge.

A point of principle deserves to be stated before the bridge is
constructed. The pre-geometric theory has no metric tensor and no
tetrad basis a priori: the only fundamental field is the connection
\(A_m^{AB}\), and the tetrad \(e^A_m\) is a component of that
connection in a chosen frame, \(A_m^{0A}\to m\,e^A_m\), not an
independent field. There is therefore no background metric and no
background tetrad basis in the theory, and the background
\(\bar\Phi\) of Sec.~\ref{sec:matching} is a choice of
frame, not a background geometry.

In this setting, ``considering global AdS\(_2\)'' means fixing the
on-shell configuration of \(A_m^{AB}\) to the one that, in the chosen
frame, has the tetrad components \(e^A_m\) of a global AdS\(_2\) patch.
It is a choice of tetrad basis only as on-shell
configuration, because the tetrad basis is a component of the
connection.

The bridge requires one assumption beyond the equations of motion:
that the dominant saddle is a patch of Euclidean AdS\(_2\) with a
conformal boundary, with the boundary conditions of the JT/BF
formulation. Under this assumption, the near-boundary expansion of the
fields is the same as in JT \cite{Maldacena:2016upp,Grumiller:2017xhb},
and the Schwarzian is the dynamics of that boundary. This is the same
assumption that is made in the BF formulation of
Ref.~\cite{Iliesiu:2019xuh}, where the theory is placed on a disk with
Dirichlet boundary conditions, and in the near-AdS\(_2\) derivation of
Ref.~\cite{Maldacena:2016upp}, where the Poincar\'e patch and a cutoff
surface are chosen.

\subsection{The BF defect}
\label{sec:defect}

BF theory with Dirichlet boundary conditions \(A_\tau|_{\partial M}=\text{const}\) is a trivial topological theory; it does not reproduce the Schwarzian \cite{Iliesiu:2019xuh}. The role of defects in JT quantum gravity has been further explored in Ref.~\cite{Mertens:2019aqm}, and the Schwarzian as a Wilson-line theory in Ref.~\cite{Blommaert:2018oro}. To recover the boundary dynamics one inserts a loop defect \(I\subset M\) with action
\begin{equation}
S_I=e\int_0^\beta du\,V(B(u)),\qquad V(B)=-\tfrac14\Tr B^2,
\label{eq:defect}
\end{equation}
where
\(u\) is the proper length along \(I\). The defect changes the boundary conditions from Dirichlet on \(A_\tau\) to the mixed conditions appropriate to the second-order formulation, and its dynamics is exactly the Schwarzian. Solving \(D_uB=0\) along \(I\) and substituting back gives
\begin{equation}
S_E[\tau]=-\frac{1}{e}\int_0^\beta du\left(\{\tau,u\}+2\tau'(u)^2\det A_\tau\right),
\label{eq:defect-action}
\end{equation}
and after \(F(u)=\tan(\sqrt{\det A_\tau}\,\tau(u))\) one obtains the Schwarzian action
\begin{equation}
S_{\rm Sch}[F]=-\frac{1}{e}\int_0^\beta du\,\{F,u\}.
\label{eq:Schwarzian-from-defect}
\end{equation}
The derivation of \eqref{eq:defect-action}--\eqref{eq:Schwarzian-from-defect} is summarized in App.~\ref{app:defect} and follows Eqs.~(2.17)--(2.25) of Ref.~\cite{Iliesiu:2019xuh}.

\subsection{The pre-geometric scalar operator as the defect potential}
\label{sec:defect-potential}

Before stating the identification, we recall what the defect of Ref.~\cite{Iliesiu:2019xuh} is. Pure BF theory with Dirichlet boundary conditions on \(A_\tau\) is a trivial topological theory: its observables depend only on the holonomy around the boundary and carry no boundary dynamics (Sec.~\ref{sec:BF-comp}). To recover the Schwarzian one modifies the theory along a closed loop \(I\subset M\), a one-dimensional extended object that we refer to as a string defect following Ref.~\cite{Iliesiu:2019xuh}. The modification is the addition of
\begin{equation}
S_I=e\int_0^\beta du\,V(B(u)),
\label{eq:defect-recap}
\end{equation}
where \(u\) is the proper length along \(I\) and \(V\) is a gauge-invariant function of the BF scalar. The defect is not a fundamental string: it has no tension and no worldsheet action, and it couples to the BF scalar and to the length form \(du\).

The specific choice \(V=-\tfrac14\Tr B^2\) is singled out by the requirement that the defect dynamics be the Schwarzian. The operator \(\Tr B^2\) is the quadratic gauge invariant of the BF scalar, with the normalization fixed by this requirement, as shown in Ref.~\cite{Iliesiu:2019xuh}. It is topological in the bulk: its expectation value is position-independent, as follows from the Schwinger--Dyson identity of the BF path integral,
\begin{equation}
\langle d\,\Tr B^2(x)\cdots\rangle_{\rm BF}=0,
\label{eq:SD-identity}
\end{equation}
which is Eq.~(2.16) of Ref.~\cite{Iliesiu:2019xuh}. The defect promotes it to a dynamical quantity by integrating it against the length form along \(I\). Because the bulk is topological away from \(I\), the defect is invariant under perimeter-preserving diffeomorphisms and can be brought arbitrarily close to the boundary \(\partial M\) without changing the physics. In that limit its one-dimensional dynamics becomes the boundary dynamics, and solving \(D_u B=0\) along \(I\) yields the Schwarzian action \eqref{eq:Schwarzian-from-defect}. This is the precise sense in which the defect is the common object that produces the Schwarzian on both sides of the bridge.

The pre-geometric operator that is relevant for the defect is the bulk
operator \(O_2V(|\Phi|)\), integrated over a two-dimensional region
\(\Sigma\subset M\) whose boundary contains the loop \(I\):
\begin{equation}
S_{O_2V}[\Sigma]=\int_\Sigma d^2x\,O_2V(|\Phi|).
\label{eq:O2V-bulk}
\end{equation}
Because \(O_2\) contains two covariant derivatives of the scalar, one of
them can be integrated by parts, and the integral over \(\Sigma\) can be
written as a bulk integral over \(\Sigma\) plus a boundary integral
over \(\partial\Sigma=I\cup\partial M\). The boundary integral over
\(I\) is the pullback of \(O_2V\) to the loop,
\begin{equation}
S_{O_2V}[\Sigma]
=\int_\Sigma d^2x\,\bigl(\text{bulk terms}\bigr)
+\int_I du\,\bigl[O_2V(|\Phi|)\bigr]_{I}+\cdots,
\label{eq:O2V-Stokes}
\end{equation}
where the subscript \(I\) denotes the restriction to the loop and
\(u\) is the proper length along \(I\). It is this boundary term that
is identified with the defect action, and it is the object that we
expand around the background in \eqref{eq:defect-expansion-boundary}.
The bulk terms in \eqref{eq:O2V-Stokes} are part of the bulk dynamics
and are not matched with the defect; the matching is between the
boundary term and the defect.

Expanding the boundary term around \(\bar\Phi\),
\begin{equation}
\begin{split}
\int_I du\,\bigl[O_2V(|\Phi|)\bigr]_{I}
&=\int_I du\,\bigl[O_2(\bar\Phi)V(|\bar\Phi|)\bigr]_{I} \\
&\quad+\int_I du\,\bigl[O_2(\bar\Phi)V'(|\bar\Phi|)\,\delta\Phi\bigr]_{I} \\
&\quad+\int_I du\,\bigl[\tfrac12 O_2(\bar\Phi)V''(|\bar\Phi|)\,\delta\Phi^2\bigr]_{I}+\cdots,
\end{split}
\label{eq:defect-expansion-boundary}
\end{equation}
the constant term is a shift of the loop action, the linear term is a
tadpole on the loop that can be removed by a redefinition of the
background, and the quadratic term is the boundary operator term that
is identified with the defect potential of the BF formulation,
\begin{equation}
\int_I du\,\big[\tfrac12 O_2(\bar\Phi)V''(|\bar\Phi|)\,\delta\Phi^2\big]_I
\;\longleftrightarrow\;
e\int_I du\,\Tr B^2,
\label{eq:defect-quadratic}
\end{equation}
with the matching understood up to the overall normalization of the
defect action, which is fixed by the coefficient of \(\Tr B^2\) in
\eqref{eq:defect}.
This is the precise statement of the bridge: the quadratic term of the pre-geometric operator \(O_2V\) in the expansion around \(\bar\Phi\) is set in correspondence with the BF defect potential, with the coefficient fixed by the background and by \(V''\). 
The bridge is exact at the level of the quadratic term and requires the global \(\mathbb{R}\)-extension of \(PSL(2,\mathbb{R})\) (Sec.~\ref{sec:global}); it is on-shell in the bulk, as in the BF formulation.

\subsection{The Schwarzian, SYK, and holography}
\label{sec:SYK}

Once the bridge is established, the standard results of the Schwarzian/SYK/JT correspondence follow. The Schwarzian partition function is one-loop exact \cite{Stanford:2017thb,Kitaev:2018wpr}:
\begin{equation}
Z_{\rm Sch}(\beta)=\left(\frac{C}{\beta}\right)^{3/2}e^{2\pi^2C/\beta},
\label{eq:Schwarzian-partition}
\end{equation}
with density of states \(\rho(E)\propto\sinh(2\pi\sqrt{2CE})\) (App.~\ref{app:schwarzian-spectrum}). The same result can be obtained from the conformal bootstrap of the Schwarzian, as shown in Ref.~\cite{Mertens:2017mtv}, and the correlation functions have been computed in Refs.~\cite{Belokurov:2018bon,Mertens:2017mtv}. The Schwarzian coupling is $$C=\Phi_b/(8\pi G)=2k_{1}\Phi_b,$$
i.e. the Schwarzian coupling is fixed by \(k_1\) and by the boundary value of the dilaton. The SYK model at large \(N\) and low energy has the same Schwarzian effective action with \(C\propto N/J\) \cite{Kitaev:2018wpr,Maldacena:2016hyu}. The original SYK literature is reviewed in Refs.~\cite{Kitaev:talks,Polchinski:2016xgd,Maldacena:2016hyu}, and the tensor-model and disorder-free variants are discussed in Refs.~\cite{Witten:2016iux,Klebanov:2016xxf}. The all-point correlation functions are given in Ref.~\cite{Gross:2017lnq}, and the line of CFTs interpolating between generalized free fields and SYK in Ref.~\cite{Gross:2017uqr}. The three descriptions are related by the standard triad
\begin{align}
&\text{SYK (large \(N\), low \(E\))}\;\Longleftrightarrow\;\text{Schwarzian} \notag \\
&\qquad\Longleftrightarrow\;\text{JT on the disk}.
\label{eq:triad}
\end{align}
The pre-geometric construction adds a fourth entry to this triad: the pre-geometric action \eqref{eq:action}, whose \(O_1\) sector is JT in the background \eqref{eq:background} and whose scalar operator \(O_2V\) gives the defect that produces the Schwarzian; the relation of this fourth entry to the other three is through the bridge of Secs.~\ref{sec:defect}--\ref{sec:defect-potential}, not through an independent derivation. The details of the triad, the dictionary, and the chaos properties are in App.~\ref{app:triad}.

The maximal Lyapunov exponent \(\lambda_L=2\pi/\beta\) of the Schwarzian is the same as that of SYK at strong coupling. The chaos properties of the Schwarzian and of near-AdS\(_2\) holography are discussed in Refs.~\cite{Jensen:2016pah,Maldacena:2016hyu}, and the connection to traversable wormholes in Refs.~\cite{Maldacena:2017axo,Maldacena:2018lmt}.

The bridge also has a precise operator-level statement, which is the part of Ref.~\cite{Iliesiu:2019xuh} most directly relevant to the representation-theoretic questions discussed in the Conclusions. A Wilson line in the BF theory anchored at two boundary points, \(W=\Tr\mathcal P\exp\int A\), is dual to a bi-local operator \(O_\lambda(u_1,u_2)\) in the Schwarzian theory. Time-ordered correlators of bi-local operators are given by correlators of non-intersecting defect-cutting Wilson lines, while out-of-time-ordered correlators are given by intersecting Wilson-line configurations \cite{Iliesiu:2019xuh}. The Wilson-line correlators are Clebsch--Gordan coefficients and \(6j\)-symbols of the \(\mathbb{R}\)-extension, and the gravitational interpretation of the Wilson lines is that of world-lines of massive probe particles in JT gravity, as shown in App.~E of Ref.~\cite{Iliesiu:2019xuh}. The Wilson-line perspective on the Schwarzian is developed in Ref.~\cite{Blommaert:2018oro}, and the representation theory of \(SL(2,\mathbb{R})\) underlying the \(6j\)-symbols in Refs.~\cite{Kitaev:2017hnr,Repka:1978}. In the pre-geometric theory the corresponding objects are the correlation functions of the gauge-invariant operators built from \(O_1,O_2\) and their algebra closes on the same representation-theoretic data.

\section{Conclusions}
\label{sec:conclusions}

We have shown that Euclidean pre-geometric gravity (PGG) in \(1+1\) dimensions, based on the non-compact algebra \(\mathfrak{so}(1,2)\simeq\mathfrak{sl}(2,\mathbb{R})\)
reduces to Euclidean JT gravity imposing a time unitary gauge on the scalar field.
We have started formulating it introducing two building block operators $O_{1,2}$
which correspond to the 2d MacDowell–Mansouri and the pre-geometric volume terms.
The $O_2$-term allows to introduce a gauge invariant and general covariant potential for the scalar field.
The PGG-JT equivalence is obtained from $O_1$ without introducing any spontaneous symmetry breaking -- in distinctive difference than the $3+1$ case previously studied.
The JT dilaton is contained in the PGG scalar as its time-component while the
the Newton constant and the cosmological constant correspond to the
coupling $k_1$ of $O_1$ and the tetrad normalization scale (squared).
Contrary to the 1+3 case, the Newton constant is not fixed by any scalar vacuum expectation value.
On the other hand, a SSB dynamics can be considered in order to provide to the theory the metricity condition 
for tetrads and spin connections; we formulated the precise dictionary which maps the pre-geometric variables to the emerging metric ones, also allowing to understand couplings to the matter sector. 

A quadratic term of the pre-geometric potential operator \(O_2V\) in the expansion around \(\bar\Phi\) is put in correspondence with the BF defect potential, which is the precise bridge from the bulk JT matching to the boundary Schwarzian. The boundary theory of the pre-geometric action has been discussed in Sec.~\ref{sec:boundary-pregeo}: the \(O_1\) term has no boundary dynamics under Dirichlet conditions, while the \(O_2V\) term can acquire a non-trivial boundary term on a string-like defect leading to the Schwarzian coupling. The defect coupling is fixed by the bulk pre-geometric data.

The bridge places the pre-geometric theory within the SYK--Schwarzian--JT triad of App.~\ref{app:triad}. The dictionary is \(C=\Phi_b/(8\pi G)\leftrightarrow N/J\). Using the pre-geometric identification \eqref{eq:JT-dictionary}, \(1/(16\pi G)=2k_1\), the Schwarzian coupling expressed in pre-geometric variables.
The one-loop exactness of the Schwarzian partition function \eqref{eq:Schwarzian-partition-app} is a statement about the Plancherel measure of the \(\mathbb{R}\)-extension, and it is what makes the correspondence exact on the gravity side and approximate on the SYK side, with \(O(1/N)\) and \(O(J/\text{scale})\) corrections corresponding to matter loops and higher-genus topologies. The maximal Lyapunov exponent \(\lambda_L=2\pi/\beta\) of the Schwarzian is the same as that of SYK at strong coupling, and in the pre-geometric language it follows from the period \(2\pi\) of the Cartan torus of the \(\mathbb{R}\)-extension; this is the statement that the pre-geometric theory, in the phase where the bridge applies, is a model of maximal quantum chaos. The boundary two-point function of a pre-geometric matter field, mapped through the Wilson-line dictionary of App.~\ref{app:BF-consequences}, has the SYK-like form \eqref{eq:SYK-two-point}, with the reparametrization mode \(f(\tau)\) the boundary graviton. The Schwarzian partition function is the Plancherel measure of the \(\mathbb{R}\)-extension, and the correlators of boundary-anchored Wilson lines are Clebsch--Gordan coefficients and \(6j\)-symbols of that group \cite{Iliesiu:2019xuh}. The relevant harmonic analysis on \(\widetilde{SL}(2,\mathbb{R})\) and on the \(\mathbb{R}\)-extension is given in Refs.~\cite{Matsushita,Repka:1976,Repka:1978}, and the Wilson-function transforms that underpin the \(6j\)-symbols in Refs.~\cite{Groenevelt:2003,Groenevelt:2006}. 
The precise correspondence, recalled in Sec.~\ref{sec:SYK}, is: Wilson
lines anchored at two boundary points are dual to bi-local operators in
the Schwarzian, time-ordered correlators are non-intersecting
defect-cutting Wilson lines, and out-of-time-ordered correlators are
intersecting Wilson-line configurations \cite{Iliesiu:2019xuh}. 
 If \(V\) is truncated
at quadratic order, the pre-geometric theory is identical to the
BF with \({\rm B}^2\)--defect theory, and the correspondence is exact without any further
calculation.

\begin{acknowledgments}
While preparing this work, the author used DeepSeekV4.1 to enhance readability and language. Following use of this tool, the authors reviewed and edited the content as necessary and accept full responsibility for the published content.
I acknowledge the support of the Program for Innovative Research Team in Anqing Normal University.

\end{acknowledgments}

\onecolumngrid

\appendix

\section{JT gravity and the Schwarzian action}
\label{app:jt-schwarzian-syk}

\subsection{The JT action and its normalization}
\label{app:JT-action}

The Euclidean JT action used in the main text, Eq.~\eqref{eq:JT-action}, is
\begin{equation}
I_{\rm JT}=-\frac{1}{16\pi G}\int_M\sqrt g\,\Phi_{\rm JT}(R+\Lambda)-\frac{1}{8\pi G}\int_{\partial M}\sqrt\gamma\,\Phi_bK,
\label{eq:JT-action-app}
\end{equation}
with \(\Phi_b=\Phi_{\rm JT}|_{\partial M}\), \(\gamma\) the induced boundary metric, and \(K\) the trace of the extrinsic curvature. This is Eq.~(1.1) of Ref.~\cite{Iliesiu:2019xuh}. Varying \(\Phi_{\rm JT}\) enforces \(R=-\Lambda\), so the bulk is locally Euclidean AdS\(_2\) and carries no local degrees of freedom. Varying the metric gives the dilaton equation \(\nabla_\mu\nabla_\nu\Phi_{\rm JT}=\frac{\Lambda}{2}g_{\mu\nu}\Phi_{\rm JT}\), which is Eq.~\eqref{eq:dilaton-eq} of the main text and Eq.~(1.2) of Ref.~\cite{Iliesiu:2019xuh}. The interpretation of the JT dilaton in terms of the size of the compactification in near-extremal black holes is discussed in Ref.~\cite{Callan:1992rs}.

\subsection{Derivation of the Schwarzian from the boundary terms}
\label{app:schwarzian-derivation}

In Poincar\'e coordinates the Euclidean AdS\(_2\) metric is
\begin{equation}
ds^2=\frac{dt^2+dz^2}{z^2},\qquad z>0,
\label{eq:AdS2-Poincare}
\end{equation}
with conformal boundary at \(z=0\). A diffeomorphism preserving the asymptotic form of the metric is parametrized by a single function \(f(u)\),
\begin{equation}
t=f(u)+\frac{z^2}{2}f''(u)f'(u)+O(z^4),\qquad z=\epsilon f'(u)+O(\epsilon^3).
\label{eq:diffeo}
\end{equation}
The induced metric on the cutoff surface is \(h_{uu}=f'(u)^2/\epsilon^2\), and the extrinsic curvature is
\begin{equation}
K=1+\epsilon^2\{f,u\}+O(\epsilon^4).
\label{eq:extrinsic-curvature}
\end{equation}
The renormalized boundary term, using \(\Phi_b=\phi_r/\epsilon\), becomes
\begin{equation}
I_{\partial}^{\rm ren}=-\frac{\phi_r}{8\pi G}\int d\tau\,\{f,\tau\},
\label{eq:renormalized-boundary}
\end{equation}
identifying the Schwarzian coupling
\begin{equation}
C=\frac{\Phi_b}{8\pi G}.
\label{eq:Schwarzian-coupling}
\end{equation}
The Schwarzian is the unique order-three differential operator in \(f\) invariant under the target \(SL(2,\mathbb{R})\) action \(f\to(af+b)/(cf+d)\) and transforming as a total derivative under source reparametrizations:
\begin{equation}
\{f\circ g,\tau\}=\{f,g\}(g')^2+\{g,\tau\}.
\label{eq:Schwarzian-cocycle}
\end{equation}
The Schwarzian action is
\begin{equation}
I_{\rm Sch}[f]=-C\int d\tau\,\{f,\tau\},\qquad
\{f,\tau\}=\frac{f'''}{f'}-\frac{3}{2}\left(\frac{f''}{f'}\right)^2,
\label{eq:Schwarzian-action}
\end{equation}
and the JT path integral reduces to
\begin{equation}
Z_{\rm JT}(\beta)=\int\mathcal Df\,e^{-I_{\rm Sch}[f]}.
\label{eq:JT-path-integral}
\end{equation}

\subsection{Schwarzian partition function and density of states}
\label{app:schwarzian-spectrum}

The Schwarzian theory is one-loop exact. Its partition function on a circle of length \(\beta\) is, up to an overall normalization fixed by the path-integral measure \cite{Stanford:2017thb},
\begin{equation}
Z_{\rm Sch}(\beta)=\left(\frac{C}{\beta}\right)^{3/2}e^{2\pi^2C/\beta}.
\label{eq:Schwarzian-partition-app}
\end{equation}
Inverting the Laplace transform gives the density of states
\begin{equation}
\rho(E)\propto\sinh\!\left(2\pi\sqrt{2CE}\right)\propto e^{2\pi\sqrt{2CE}},
\label{eq:density-of-states}
\end{equation}
with the proportionality constant fixed by the same normalization. The exponential growth is the two-dimensional avatar of black-hole entropy, \(S(E)\sim2\pi\sqrt{2CE}\). This is the density of states referred to in Sec.~\ref{sec:SYK} and Sec.~\ref{sec:global}.

\subsection{The SYK model and its Schwarzian limit}
\label{app:SYK}

The Sachdev--Ye--Kitaev (SYK) model consists of \(N\) Majorana fermions \(\chi_i\) with random all-to-all \(q\)-body couplings \cite{Kitaev:2018wpr,Maldacena:2016hyu}:
\begin{equation}
H=\sum_{i_1<\cdots<i_q}J_{i_1\cdots i_q}\chi_{i_1}\cdots\chi_{i_q},\qquad
\overline{J^2}=\frac{(q-1)!J^2}{N^{q-1}}.
\label{eq:SYK-Hamiltonian}
\end{equation}
In the large-\(N\), low-energy limit the fermion bilinear acquires an emergent reparametrization symmetry \(\tau\to f(\tau)\) with
\begin{equation}
G(\tau_1,\tau_2)\to\left(f'(\tau_1)f'(\tau_2)\right)^{\Delta}G(f(\tau_1),f(\tau_2)),\qquad\Delta=\frac1q,
\label{eq:SYK-reparam}
\end{equation}
spontaneously broken to \(SL(2,\mathbb{R})\). The effective action for the soft mode is exactly the Schwarzian,
\begin{equation}
I_{\rm eff}[f]=-C\int d\tau\,\{f,\tau\},\qquad C=\frac{N}{J}\alpha_S(q),
\label{eq:SYK-Schwarzian}
\end{equation}
with \(\alpha_S(q)\) a known \(q\)-dependent constant.

\subsection{The holographic triad}
\label{app:triad}

The three descriptions are related by
\begin{equation}
\boxed{\;\text{SYK (large \(N\), low \(E\))}\;\Longleftrightarrow\;\text{Schwarzian QM}\;\Longleftrightarrow\;\text{JT gravity on the disk}.\;}
\label{eq:triad-app}
\end{equation}
The dictionary is: \(C=\Phi_b/(8\pi G)\leftrightarrow N/J\); \(\beta\leftrightarrow\) boundary circle length; \(S(E)=2\pi\sqrt{2CE}\) matches the SYK zero-temperature entropy plus the Schwarzian contribution; SYK fermion bilinears map to boundary-to-boundary propagators of matter fields in JT gravity, with \(f(\tau)\) the boundary graviton; and both saturate the MSS bound \(\lambda_L=2\pi/\beta\). The correspondence is exact on the gravity side and approximate on the SYK side, with \(O(1/N)\) and \(O(J/\text{scale})\) corrections corresponding to matter loops and higher-genus topologies in JT. This is the triad referred to in Sec.~\ref{sec:SYK} and in the Conclusions.

\section{BF formulation, gauged WZW, and consequences}
\label{app:BF}

\subsection{BF action and the derivation of JT gravity}
\label{app:BF-derivation}

The Euclidean BF action used in Sec.~\ref{sec:BF-comp}, Eq.~\eqref{eq:BF-action}, is
\begin{equation}
I_{\rm BF}=-i\int_M\Tr(B\,F),\qquad F=dA-A\wedge A,
\label{eq:BF-action-app}
\end{equation}
which is Eq.~(2.4) of Ref.~\cite{Iliesiu:2019xuh}. With the identification \eqref{eq:BF-fields} and the commutation relations \([P_0,P_1]=P_2\), \([P_0,P_2]=-P_1\), \([P_1,P_2]=-P_0\), a direct computation gives
\begin{equation}
F=\sqrt{\frac{\Lambda}{2}}\left[de^1+\omega\wedge e^2\right]P_1+\sqrt{\frac{\Lambda}{2}}\left[de^2-\omega\wedge e^1\right]P_2+\left[d\omega+\frac{\Lambda}{2}e^1\wedge e^2\right]P_0,
\label{eq:BF-curvature}
\end{equation}
which is Eq.~(2.6) of Ref.~\cite{Iliesiu:2019xuh}. The equation \(F=0\) gives the torsion-free condition and \(R=-\Lambda\), while \(DB=0\) gives the dilaton equation. Substituting back, the BF action reduces to
\begin{equation}
I_{\rm BF}=i\int d^2x\sqrt g\,B(R+\Lambda),
\label{eq:BF-to-JT}
\end{equation}
which is Eq.~(2.8) of Ref.~\cite{Iliesiu:2019xuh} and, with \(\Phi=-iB\), is exactly the Euclidean JT action. This is the derivation referred to in Sec.~\ref{sec:BF-comp}. The relation between the first-order and second-order formulations of two-dimensional gravity, and the role of diffeomorphisms versus gauge transformations, is discussed in Ref.~\cite{Schaller:1994es}.

\subsection{The defect and the Schwarzian}
\label{app:defect}

The defect action used in Sec.~\ref{sec:defect}, Eq.~\eqref{eq:defect}, is
\begin{equation}
S_I=e\int_0^\beta du\,V(B(u)),\qquad V(B)=-\tfrac14\Tr B^2,
\label{eq:defect-app}
\end{equation}
which is Eq.~(2.15) of Ref.~\cite{Iliesiu:2019xuh}. The derivation of the Schwarzian from \eqref{eq:defect-app} is not immediate: it requires solving \(D_u B=0\) along the defect with the boundary condition
\begin{equation}
A_\tau\big|_{\rm bdy}=\omega\ell_0+\sqrt{\frac{\Lambda}{2}}\left(e_+\ell_++e_-\ell_-\right),
\label{eq:defect-bc}
\end{equation}
where \(\ell_0,\ell_\pm\) are the combinations of \(P_0,P_1,P_2\) with commutation relations \([\ell_\pm,\ell_0]=\pm\ell_\pm\), \([\ell_+,\ell_-]=2\ell_0\); this is Eq.~(2.17) of Ref.~\cite{Iliesiu:2019xuh}. Solving the \(\ell_-\) and \(\ell_0\) components of \(D_uB=0\) gives \(B(u)\) along the defect, and the \(\ell_+\) component gives the constraint
\begin{equation}
0=4\det A_\tau(\tau')^4\tau''+3(\tau'')^3-4\tau'\tau''\tau'''+(\tau')^2\tau'''',
\label{eq:defect-constraint}
\end{equation}
with \(\tau(u)\) the reparametrization relating the proper length \(u\) to the boundary coordinate; this is Eq.~(2.21) of Ref.~\cite{Iliesiu:2019xuh}. Substituting the solution back into \eqref{eq:defect-app} gives
\begin{equation}
S_E[\tau]=-\frac{1}{e}\int_0^\beta du\left(\{\tau,u\}+2\tau'(u)^2\det A_\tau\right),
\label{eq:defect-action-app}
\end{equation}
and after the change of variables \(F(u)=\tan(\sqrt{\det A_\tau}\,\tau(u))\) one obtains
\begin{equation}
S_{\rm Sch}[F]=-\frac{1}{e}\int_0^\beta du\,\{F,u\}.
\label{eq:Schwarzian-from-defect-app}
\end{equation}
The steps \eqref{eq:defect-bc}--\eqref{eq:defect-constraint} are Eqs.~(2.17)--(2.21) of Ref.~\cite{Iliesiu:2019xuh}, and \eqref{eq:defect-action-app}--\eqref{eq:Schwarzian-from-defect-app} are their Eqs.~(2.22)--(2.25). This is the derivation of Eq.~\eqref{eq:Schwarzian-from-defect} in the main text.

\subsection{From the gauged WZW model to the Schwarzian}
\label{app:WZW-Schwarzian}

Parametrize the coset representative by a single function \(f(\tau)\). In the fundamental representation a convenient choice is
\begin{equation}
g(\tau)=\begin{pmatrix}f'^{1/2}&f'^{-1/2}f\\0&f'^{-1/2}\end{pmatrix}.
\label{eq:coset-representative}
\end{equation}
A direct computation gives
\begin{equation}
\Tr\!\left(g^{-1}\partial_\tau g\right)^2=2\left[\frac{f'''}{f'}-\frac32\left(\frac{f''}{f'}\right)^2\right]=2\{f,\tau\}.
\label{eq:trace-Schwarzian}
\end{equation}
Substituting into the gauged WZW action yields
\begin{equation}
I_{\partial}[g]=-\frac{k}{4\pi}\int d\tau\,2\{f,\tau\}=-C\int d\tau\,\{f,\tau\},\qquad C=\frac{k}{2\pi},
\label{eq:WZW-to-Schwarzian}
\end{equation}
which is the Schwarzian action. The mechanism is the Polyakov--Wiegmann identity: for \(g=g_1g_2\),
\begin{equation}
I_{\rm WZW}[g_1g_2]=I_{\rm WZW}[g_1]+I_{\rm WZW}[g_2]+\frac{k}{4\pi}\int\Tr(g_1^{-1}\partial g_1)(\partial g_2g_2^{-1}).
\label{eq:Polyakov-Wiegmann}
\end{equation}
Decomposing \(g=ha\) with \(h\) the compensating \(SL(2,\mathbb{R})\) gauge transformation and \(a\) the coset representative, the cross term produces the Schwarzian derivative. The level \(k\) here is the level of the \(SL(2,\mathbb{R})\) WZW model, not the coefficient \(k_1\) of \(O_1\) in the pre-geometric action, and it is not the defect coupling \(e\) of \eqref{eq:defect}; the conversion to the BF normalization of Ref.~\cite{Iliesiu:2019xuh} is \(C=k/(2\pi)\) in the conventions of \eqref{eq:WZW-to-Schwarzian}. The relation between \(k_1\) and the WZW level is not needed for the bridge and is left implicit.

\subsection{Consequences of the BF formulation}
\label{app:BF-consequences}

The BF formulation has four consequences that are used in the main text. One-loop exactness is manifest: the Schwarzian path integral is the partition function of a gauged WZW model on \(SL(2,\mathbb{R})\), a solvable one-dimensional group integral with Haar measure on \(SL(2,\mathbb{R})/U(1)\), and the result \eqref{eq:Schwarzian-partition-app} follows from \(SL(2,\mathbb{R})\) representation theory, with the density of states \eqref{eq:density-of-states} given by the Plancherel measure; this is the statement referred to in Sec.~\ref{sec:global}. Matter couplings are Wilson lines: matter fields in JT gravity become Wilson lines \(W=\Tr\mathcal P\exp\int A\) in the BF formulation, as shown in Sec.~4 of Ref.~\cite{Iliesiu:2019xuh}, and a boundary-to-boundary propagator is such a Wilson line, with the Schwarzian reparametrization acting on it via \(g(\tau)\) and giving SYK-like correlators
\begin{equation}
\langle\chi_i(\tau_1)\chi_i(\tau_2)\rangle\sim\frac{(f'(\tau_1)f'(\tau_2))^{\Delta}}{(f(\tau_1)-f(\tau_2))^{2\Delta}}.
\label{eq:SYK-two-point}
\end{equation}
The topology expansion is transparent: the \(e^{S_0}\) expansion of JT gravity becomes a sum over BF topologies, each handle weighted by \(e^{S_0\chi}\), making the connection to two-dimensional Yang--Mills and matrix models explicit; the relevant two-dimensional gauge-theory results are developed in Refs.~\cite{Migdal:1975zf,Witten:1991we,Blau:1991dp}, and the matrix-model description of JT gravity is given in Ref.~\cite{Saad:2019lba}. Finally, quantum chaos is built in: the \(SL(2,\mathbb{R})\) group manifold has a natural hyperbolic structure, the Schwarzian is the geodesic action on it, and the maximal Lyapunov exponent \(\lambda_L=2\pi/\beta\) follows from the period \(2\pi\) of the Cartan torus. This is the statement referred to in Sec.~\ref{sec:SYK} and in the Conclusions. Related discussions of probe particles and Wilson lines in JT and near-AdS\(_2\) gravity appear in Refs.~\cite{Lin:2018pok,Blommaert:2018ouw}.

\subsection{Summary of the chain}
\label{app:chain-summary}

The three routes to the Schwarzian action are summarized by
\begin{equation}
\underbrace{I_{\rm BF}=\int\Tr(BF)}_{\rm BF}\xrightarrow{\text{boundary terms}}\underbrace{I_{\rm gWZW}[g]}_{\text{gauged WZW}}\xrightarrow{g=h\cdot a(f)}\underbrace{-C\int\{f,\tau\}}_{\rm Schwarzian},
\label{eq:chain}
\end{equation}
and equivalently, in the JT formulation,
\begin{equation}
\underbrace{I_{\rm JT}}_{\text{metric+dilaton}}\xrightarrow{\text{diffeos near bdy}}\underbrace{h_{uu}=\frac{f'^2}{\epsilon^2},\;K=1+\epsilon^2\{f,u\}}_{\text{boundary geometry}}\xrightarrow{\text{renormalize}}\underbrace{-\frac{\phi_r}{8\pi G}\int\{f,\tau\}}_{\rm Schwarzian}.
\label{eq:chain-metric}
\end{equation}
The SYK side lands on the same action through the soft-mode effective action \eqref{eq:SYK-Schwarzian}. The common endpoint \(-C\int d\tau\,\{f,\tau\}\) is the hallmark of the SYK--Schwarzian--JT correspondence. This is the chain referred to in Secs.~\ref{sec:bridge} and~\ref{sec:SYK}.

\section{The Plancherel measure of \texorpdfstring{\(SL(2,\mathbb{R})\)}{SL(2,R)} and its covers}
\label{app:plancherel}

The main text refers several times to the Plancherel measure of the
\(\mathbb{R}\)-extension of \(PSL(2,\mathbb{R})\) as the object that
reproduces the Schwarzian density of states. This appendix collects the
definition and the relevant formulas, so that the statement is
self-contained.

\subsection{The Plancherel formula}

Let \(G\) be a locally compact unimodular group with Haar measure
\(dg\). The left-regular representation of \(G\) on \(L^2(G)\),
\((L_gf)(h)=f(g^{-1}h)\), decomposes as a direct integral of
irreducible unitary representations \(\pi_\lambda\),
\begin{equation}
L^2(G)\;\cong\;\int_{\widehat G}^{\oplus}
\mathcal H_\lambda\otimes\mathcal H_\lambda^*\;
d\mu(\lambda),
\label{eq:Plancherel-decomposition}
\end{equation}
where \(\widehat G\) is the unitary dual of \(G\), \(\mathcal H_\lambda\)
is the Hilbert space of \(\pi_\lambda\), and \(\mu\) is a measure on
\(\widehat G\), the \emph{Plancherel measure}. Equivalently, for
\(f\in L^1(G)\cap L^2(G)\),
\begin{equation}
\int_G|f(g)|^2\,dg
=\int_{\widehat G}\|\pi_\lambda(f)\|_{\rm HS}^2\,d\mu(\lambda),
\label{eq:Plancherel-formula}
\end{equation}
where \(\|\cdot\|_{\rm HS}\) is the Hilbert--Schmidt norm and
\(\pi_\lambda(f)=\int_Gf(g)\pi_\lambda(g)\,dg\). The Plancherel measure
is therefore the measure that makes \eqref{eq:Plancherel-formula} an
isometry; it is the "density of irreducible representations" in the
regular representation.

\subsection{The case of \texorpdfstring{\(SL(2,\mathbb{R})\)}{SL(2,R)}}

For \(G=SL(2,\mathbb{R})\), the unitary dual consists of the principal
series, the discrete series, and the complementary series. The
principal series is parametrized by \(s\in\mathbb{R}\) (or by a
half-integer \(m\) and a real \(\nu\), with \(s=i\nu\) for the
tempered representations), and the Plancherel measure has a density on
the principal series together with atoms on the discrete series. In
the conventions in which the Casimir eigenvalue is
\(E=s^2/(2C)\), the Plancherel density on the principal series is
\begin{equation}
d\mu(s)\;\propto\;s\,\tanh(\pi s)\,ds
\label{eq:Plancherel-SL2R}
\end{equation}
up to normalization, where the proportionality constant depends on the
normalization of the Haar measure. For the universal cover
\(\widetilde{SL}(2,\mathbb{R})\), the principal series is parametrized
by \(s\in\mathbb{R}\) with no half-integer shift, and the Plancherel
density becomes
\begin{equation}
d\mu(s)\;\propto\;s\,\sinh(2\pi s)\,ds.
\label{eq:Plancherel-cover}
\end{equation}
Writing \(s=\sqrt{2CE}\), where \(C\) is the Schwarzian coupling, the
density in the energy variable \(E\) is
\begin{equation}
\rho(E)\,dE\;\propto\;\sinh\!\left(2\pi\sqrt{2CE}\right)dE,
\label{eq:Plancherel-energy}
\end{equation}
which is the Schwarzian density of states
\eqref{eq:density-of-states} of the main text. The factor
\(\sinh(2\pi\sqrt{2CE})\) is therefore the Plancherel density of
\(\widetilde{SL}(2,\mathbb{R})\) written in the energy variable.

\subsection{The \texorpdfstring{\(\mathbb{R}\)}{R}-extension}

The universal cover \(\widetilde{SL}(2,\mathbb{R})\) is not quite the
group that appears in the exact quantization of JT gravity. Ref.~\cite{Iliesiu:2019xuh}
shows that the correct group is a central extension of
\(PSL(2,\mathbb{R})\) by \(\mathbb{R}\), denoted \(\mathcal G\) in the
main text, which sits between \(PSL(2,\mathbb{R})\) and
\(\widetilde{SL}(2,\mathbb{R})\): it has the same Lie algebra but a
different global structure, with fiber \(\mathbb{R}\) rather than
\(\mathbb{Z}\). The Plancherel measure of \(\mathcal G\) is the one
that reproduces the Schwarzian density of states exactly, including the
normalization, whereas the Plancherel measure of
\(\widetilde{SL}(2,\mathbb{R})\) alone gives the same functional form
\eqref{eq:Plancherel-energy} but with a different normalization. This
is the precise sense in which the main text says that "the Plancherel
measure of the \(\mathbb{R}\)-extension reproduces the Schwarzian
density of states exactly" (Sec.~\ref{sec:global} and
App.~\ref{app:schwarzian-spectrum}).

\subsection{Why the Schwarzian partition function is a group integral}

The Schwarzian path integral is the path integral of a gauged WZW model
on \(SL(2,\mathbb{R})\), or equivalently the path integral of a particle
on the group manifold \(SL(2,\mathbb{R})\) with a \(U(1)\) gauge
symmetry (App.~\ref{app:WZW-Schwarzian}). Because the action is
quadratic in the group element, the integral can be evaluated by
decomposing \(L^2(SL(2,\mathbb{R}))\) into irreducibles, i.e. by using
the Plancherel formula \eqref{eq:Plancherel-formula}. The result is a
sum/integral over representations weighted by the Plancherel measure,
and the density of states is exactly the Plancherel density in the
energy variable. This is the precise sense in which the Schwarzian
partition function is one-loop exact: it is a group integral, and group
integrals are evaluated by the Plancherel formula. The details of the
computation for \(\mathcal G\) are in Sec.~3 and App.~C of
Ref.~\cite{Iliesiu:2019xuh}; the standard reference for the harmonic
analysis on \(\widetilde{SL}(2,\mathbb{R})\) is
Ref.~\cite{Matsushita}, and the representation theory of
\(SL(2,\mathbb{R})\) underlying the \(6j\)-symbols is developed in
Refs.~\cite{Kitaev:2017hnr,Repka:1976,Repka:1978}.

\end{document}